\documentclass[
  aps,prl,reprint,twocolumn,10pt,notitlepage,
  superscriptaddress,longbibliography,floatfix
]{revtex4-2}
\usepackage[T1]{fontenc}
\usepackage[utf8]{inputenc}
\usepackage{amsmath,amssymb,amsfonts,mathtools,bm,braket}
\usepackage{array}[=2016-10-06]
\usepackage{graphicx,booktabs,xcolor}
\definecolor{inkblue}{HTML}{19476B}
\usepackage{hyperref}
\hypersetup{
  colorlinks=true,linkcolor=inkblue,citecolor=inkblue,urlcolor=inkblue,
  pdftitle={Parallel escape of cultivated magic states into quantum LDPC codes},
  pdfauthor={Kun Liu, Shifan Xu, Yongshan Ding}
}
\usepackage[nameinlink,noabbrev]{cleveref}

\graphicspath{{figs/}}

\crefname{figure}{Fig.}{Figs.}
\crefname{table}{Table}{Tables}
\crefname{equation}{Eq.}{Eqs.}
\crefname{appendix}{Appendix}{Appendices}
\crefname{section}{Appendix}{Appendices}

\begin{document}
\title{Parallel escape of cultivated magic states into quantum LDPC codes}

\author{Kun Liu}
\email{kun.liu.kl944@yale.edu}
\affiliation{Department of Computer Science, Yale University, New Haven,
Connecticut 06511, USA}
\affiliation{Yale Quantum Institute, Yale University, New Haven, Connecticut
06511, USA}

\author{Shifan Xu}
\affiliation{Yale Quantum Institute, Yale University, New Haven,
Connecticut 06511, USA}
\affiliation{Department of Applied Physics, Yale University, New
Haven, Connecticut 06511, USA}

\author{Yongshan Ding}
\email{yongshan.ding@yale.edu}
\affiliation{Department of Computer Science, Yale University, New Haven,
Connecticut 06511, USA}
\affiliation{Yale Quantum Institute, Yale University, New Haven, Connecticut
06511, USA}
\affiliation{Department of Applied Physics, Yale University, New Haven,
Connecticut 06511, USA}

\date{\today}

\begin{abstract}
  Magic state cultivation offers a low-overhead approach to
  high-fidelity $T$ states, yet prior protocols target
  single-logical-qubit topological codes. Meanwhile, recent advances
  in quantum low-density parity-check (qLDPC) codes promise
  substantial reductions in fault-tolerant overhead through higher
  encoding rates, making efficient $T$-state preparation on qLDPC
  architectures essential. We formulate
  \emph{parallel escape}: transferring $m$ independently cultivated $T$ states
  simultaneously into designated logical qubits of one shared qLDPC host block.
  We construct two circuit-level methods: in-place code switching and logical
  teleportation via homomorphic CNOTs. We evaluate both under open-boundary
  postselection at $p = 10^{-3}$ uniform circuit-level depolarizing noise.
  More specifically, in-place code switching loads all eight logical qubits of a
  $[[56,8,6]]$ self-dual bivariate bicycle code with cultivated $T$
  states at mean marginal infidelity $8.97 \times 10^{-7}$ and
  spacetime cost $1.36 \times 10^{4}$ active qubit-ticks per
  delivered $T$ state.
  Homomorphic CNOTs teleport four cultivated $T$ states into a
  $[[72,12,6]]$ Half-Gross
  code at infidelity $2.93 \times 10^{-6}$ and spacetime cost
  $4.03 \times 10^{4}$ under soft postselection.
  On the $[[144,12,12]]$ Gross code, full-block 12-state homomorphic
  CNOT teleportation reaches infidelity $1.20 \times 10^{-6}$ at $p =
  10^{-3}$ with low whole-batch yield; at $p = 10^{-4}$, it reaches $37.6\%$
  end-to-end acceptance and infidelity $3.95 \times 10^{-9}$.
  These results bridge magic state cultivation and high-rate qLDPC
  architectures, charting a practical path toward low-overhead magic
  state preparation in multi-qubit blocks.
\end{abstract}
\maketitle

Because the Eastin-Knill theorem~\cite{eastin_restrictions_2009} forbids a
single code from supporting a universal transversal gate set, many
fault-tolerant architectures implement non-Clifford gates using magic
states~\cite{gottesman_quantum_1999,bravyi_universal_2005}. Magic state
preparation and low-overhead logical memory place distinct demands on code
structure, so they typically favor different error-correcting codes.
Preparation benefits from small codes that produce and verify states at low
cost~\cite{chamberland_very_2020}. For example, magic state cultivation
efficiently prepares high-fidelity $T$ states on small two-dimensional color
codes, such as the $[[7,1,3]]$ Steane
code~\cite{gidney_magic_2024,hirano_efficient_2025}.
In contrast, computation and storage favor high-rate quantum
low-density parity-check (qLDPC) codes,
such as bivariate bicycle (BB) codes~\cite{bravyi2024memory,yoder2025tour}.
These codes pack many logical qubits into one block and support
long-term memory and logical computation, substantially reducing physical qubit
overhead.

Bridging these two regimes, namely preparing high-fidelity magic states in
high-rate qLDPC memory, remains a key architectural challenge. Direct in-situ
injection into a qLDPC block avoids external
sources~\cite{liu_-situ_2026}, but starts at physical gate error
rates and thus still requires further distillation. A natural alternative is a
heterogeneous architecture that pairs dedicated magic-state codes with high-rate
memory codes~\cite{stein_hetec_2025}, making cross-code state transfer an
integral part of magic state preparation. However, existing cross-code schemes
either target low-rate surface codes, such as zero-level distillation from the
Steane code~\cite{itogawa_efficient_2025}, or rely on specialized, structurally
matched code families, such as teleporting $\mathrm{CCZ}$ states prepared via
transversal gates from tricycle codes into quadcycle memory
codes~\cite{menon_single-shot_2026}.

\begin{figure*}[t]
  \centering
  \includegraphics[width=\textwidth]{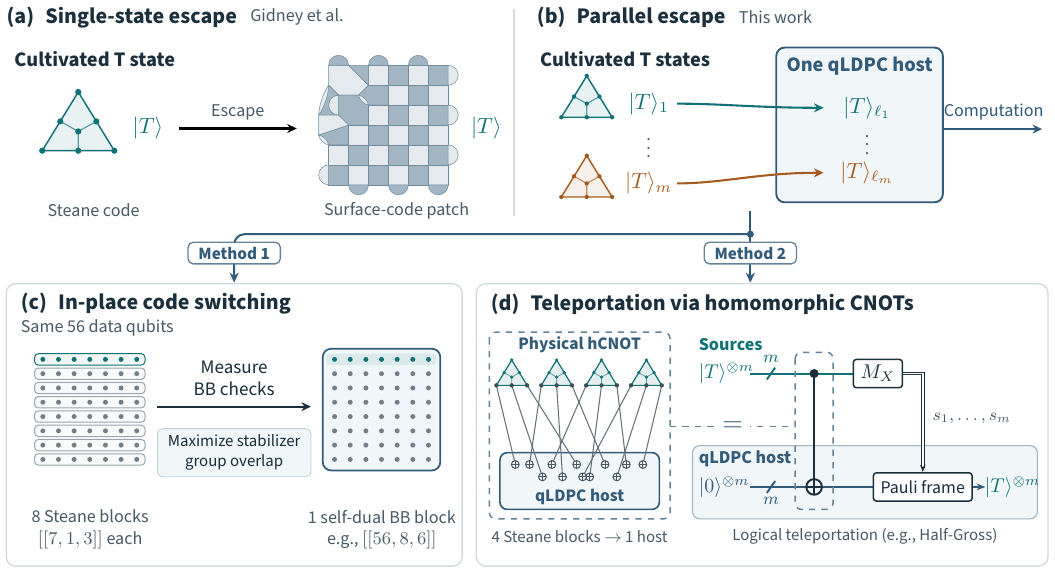}
  \caption{\textbf{Parallel escape into a shared qLDPC host.}
    (a) In the single-state escape of Gidney \textit{et
    al.}~\cite{gidney_magic_2024}, grafting expands a $[[7,1,3]]$ Steane code
    block holding one cultivated $T$ state into one larger surface-code patch.
    (b) In parallel escape, $m$ independent Steane source blocks transfer
    cultivated $T$ states simultaneously into designated target logical qubits
    $\ell_1, \dots, \ell_m$ of one shared qLDPC host block via two methods,
    after which the host continues into computation.
    (c) Method 1, in-place code switching: eight $[[7,1,3]]$ Steane
    source blocks
    occupy the 56 physical data qubits of one $[[56,8,6]]$ self-dual BB host
    block. Aligning the Steane blocks with the BB row symmetry maximizes
    stabilizer-group overlap while preserving each row's logical $X$ and $Z$
    operators (highlighted row).
    (d) Method 2, logical teleportation via homomorphic CNOTs (hCNOTs):
    cross-block physical CNOTs between disjoint source blocks and one qLDPC host
    (left, e.g., four Steane blocks into Half-Gross) implement parallel logical
    CNOTs on $m$ logical qubits (dashed boxes, right).
    Destructive $X$-basis readout of source block $j$ yields bit $s_j$ for the
  host $\bar{Z}_{\ell_j}^{\mathrm{host}}$ Pauli-frame update.}
  \label{fig:pesc-protocol}
\end{figure*}

A promising route is to pair magic state cultivation with general high-rate
qLDPC codes, such as BB codes. This approach avoids both limitations, combining
compact, planar $T$-state preparation with high-rate storage. In
particular, prior cultivation protocols let a single
cultivated state escape into a larger surface-code
block~\cite{gidney_magic_2024,hirano_efficient_2025}
[\Cref{fig:pesc-protocol}(a)]. A high-rate $[[n,k,d]]$ qLDPC block, however,
encodes multiple ($k > 1$) logical qubits, so filling such a densely packed
block efficiently with magic states requires transferring multiple states in
parallel.

Hence in this Letter, we study \emph{parallel escape}: we transfer a
\emph{batch} of $m \le k$ independently cultivated logical $T$ states
simultaneously into target logical qubits $\ell_1, \dots, \ell_m$ of one shared
host block [\Cref{fig:pesc-protocol}(b)]. Notably, because all $m$ states enter
the same host block, parallel escape presents challenges distinct from
single-state escape: the $m$ states share the host checks and succeed or fail as
one batch, and single-state escape metrics cannot predict whole-batch
acceptance, correlated errors across logical qubits, or spacetime cost per
delivered $T$ state.

Specifically, we construct and benchmark two circuit-level methods for
parallel escape from $[[7,1,3]]$ Steane source blocks into qLDPC host blocks.
The first method is \emph{in-place code switching}
[\Cref{fig:pesc-protocol}(c)].
The second method is \emph{logical teleportation via homomorphic CNOTs}
(hCNOTs)~\cite{benhemou2026chain} [\Cref{fig:pesc-protocol}(d)]. We evaluate
both methods under \emph{open-boundary
postselection}~\cite{mehta_practical_2026},
so the host block remains unmeasured for subsequent computation. We simulate
the cultivation sources exactly with a non-Clifford
simulator~\cite{chase_clifft_2026} and couple them to stabilizer circuit
simulations of the host blocks~\cite{gidney2021stim}. At physical error rate
$p = 10^{-3}$, in-place switching reaches mean marginal infidelities down to
$8.80 \times 10^{-7}$ across five self-dual BB hosts ($V_T = 1.36 \times 10^{4}$
  active qubit-ticks per delivered $T$ state on the eight-state $[[56,8,6]]$
host). Under soft postselection at $p = 10^{-3}$, hCNOT teleportation achieves
$2.93 \times 10^{-6}$ ($V_T = 4.03 \times 10^{4}$) on the four-state
$[[72,12,6]]$ Half-Gross host and $1.20 \times 10^{-6}$ on the 12-state
$[[144,12,12]]$ Gross host (improving to $3.95 \times 10^{-9}$ at
$p = 10^{-4}$).

\emph{Parallel escape and open-boundary postselection.---}Consider $m$
independent $[[7,1,3]]$ Steane source blocks, each holding a cultivated
$\ket{T}$ state. We transfer these states into $m \le k$ designated target
logical qubits $\ell_1, \dots, \ell_m$ of one $[[n,k,d]]$ qLDPC host block. Let
$(\bar{X}_j^{\mathrm{src}}, \bar{Z}_j^{\mathrm{src}})$ denote the logical Pauli
generators of source block $j \in \{1, \dots, m\}$, and let
$(\bar{X}_{\ell_j}^{\mathrm{host}}, \bar{Z}_{\ell_j}^{\mathrm{host}})$ denote
the conjugate logical Pauli generators of host logical qubit $\ell_j$. Without
noise, parallel escape implements the map
\begin{equation}
  \bar{X}_j^{\mathrm{src}} \mapsto (-1)^{u_j}\bar{X}_{\ell_j}^{\mathrm{host}},
  \qquad
  \bar{Z}_j^{\mathrm{src}} \mapsto (-1)^{v_j}\bar{Z}_{\ell_j}^{\mathrm{host}},
  \label{eq:logical-map}
\end{equation}
for all $j = 1, \dots, m$. The sign bits $u_j, v_j \in \{0, 1\}$ come from the
physical measurement record and update the host Pauli frame
(\Cref{app:constructions}).

\begin{figure*}[t]
  \centering
  \includegraphics[width=\textwidth]{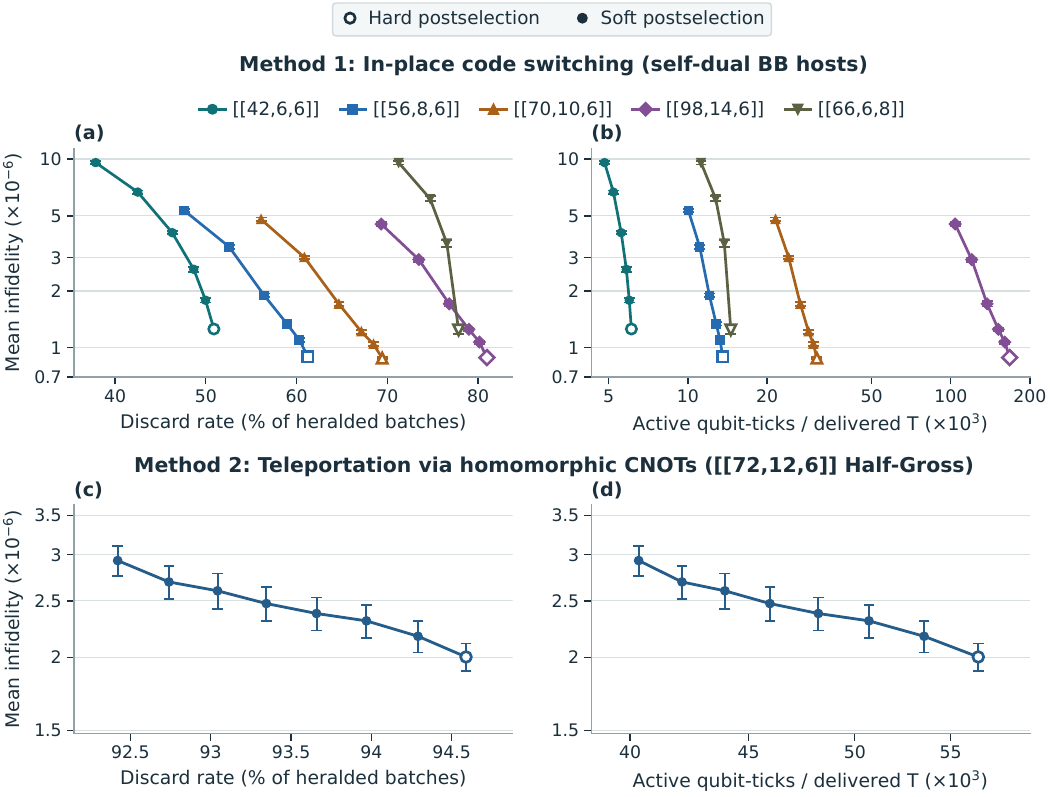}
  \caption{\textbf{Cost and quality of parallel escape under open-boundary
    postselection at $p = 10^{-3}$.}
    All panels plot the mean marginal infidelity $\bar{\epsilon}_T$
    [\Cref{eq:mean-infidelity}] conditioned on batch acceptance $A$. Left panels
    (a,c) show the escape discard rate $1 - P(A \mid C)$ on heralded batches.
    Right panels (b,d) show the spacetime cost $V_T$ [\Cref{eq:spacetime-cost}]
    in active qubit-ticks per delivered $T$ state for synchronous starts,
    assuming native scheduled gates, immediate feedback, and no buffering or
    extra routing.
    Open symbols mark hard postselection, which accepts a batch only when all
    monitored check parities vanish. Filled symbols show soft postselection,
    which progressively accepts more low-risk nonzero check outcomes to trade
    fidelity for higher yield.
    (a,b) Method 1, in-place code switching into five fully occupied
    self-dual BB
    hosts (shown for $\bar{\epsilon}_T \le 10^{-5}$). Hard-postselection
    infidelities span $8.80 \times 10^{-7}$ to $1.26 \times 10^{-6}$. The
    $[[66,6,8]]$ host is reached in two steps via the $[[42,6,6]]$ code.
    (c,d) Method 2, logical teleportation via hCNOTs from four Steane source
    blocks into target logical qubits $0$--$3$ of one $[[72,12,6]]$ Half-Gross
    host. Eight representative operating points span from hard postselection to
    accepting all vetted post-hCNOT host $Z$ syndromes, with the risk ranking
    calibrated and evaluated on disjoint samples
    (\Cref{app:constructions,app:boundary}).
  Error bars show pointwise approximate $95\%$ simulation intervals.}
  \label{fig:pesc-tradeoff}
\end{figure*}

In our scheme, all $m$ source blocks start cultivation synchronously without
buffering. Let
$C$ denote the \emph{source heralding} event in which all $m$ source blocks pass
their physical cultivation checks. Let $A \subseteq C$ denote the \emph{batch
acceptance} event in which the transfer passes postselection and all $m$ states
are delivered together. Following the open-boundary
criterion~\cite{mehta_practical_2026}, the batch acceptance decision depends
only on the \emph{physical measurement record} available at delivery time. This
record includes the source cultivation checks, the host check outcomes measured
during transfer, and any destructive source readout after a source block
finishes its role. The host data qubits remain unmeasured so computation can
continue. Under \emph{hard postselection}, we accept a heralded batch only when
every monitored check parity vanishes. Under \emph{soft postselection}, we also
accept batches whose nonzero check outcomes fall within a preselected set of
low-risk syndromes, trading a small increase in infidelity for higher batch
acceptance (\Cref{app:constructions,app:boundary}).
When evaluating output quality, an \emph{ideal terminal syndrome} of the host
block enters only after batch acceptance for diagnostic Pauli-frame recovery
(\Cref{app:boundary}).

We define three metrics to compare different parallel escape protocols. First,
output quality is the \emph{mean marginal infidelity} conditioned on batch
acceptance,
\begin{equation}
  \bar{\epsilon}_T = \frac{1}{m}\sum_{j=1}^{m}
  \left(1 - \braket{T | \rho_{\ell_j \mid A} | T}\right).
  \label{eq:mean-infidelity}
\end{equation}
Here $\rho_{\ell_j \mid A}$ is the reduced density matrix of host logical qubit
$\ell_j$ after diagnostic recovery. Second, yield is measured by the
\emph{escape discard rate} $1 - P(A \mid C)$ on heralded batches and the
\emph{end-to-end acceptance} $P(A)$ per synchronous start. Third, resource
overhead is the \emph{spacetime cost} per delivered $T$ state,
\begin{equation}
  V_T = \frac{\mathbb{E}[V_{\mathrm{attempt}}]}{m\,P(A)},
  \label{eq:spacetime-cost}
\end{equation}
in active qubit-ticks per delivered $T$ state. Here $V_{\mathrm{attempt}}$
counts active physical qubits over time across source cultivation, overlapping
host preparation, failed attempts, and early aborts at physical source checks
(\Cref{app:operating_points}).

\emph{Method 1: In-place code switching.---}In-place code switching uses the
physical data qubits of the source blocks directly as the data qubits of the
host block [\Cref{fig:pesc-protocol}(c)]. We place $m = k$ Steane source blocks
on disjoint seven-qubit rows of a self-dual BB host code~\cite{xu_batched_2025}.
This host code has identical check matrices $H_X = H_Z$. On row $j$, the
weight-7 operators $X^{\otimes 7}$ and $Z^{\otimes 7}$ serve simultaneously as
the logical generators of source block $j$ and host logical qubit $\ell_j$:
\begin{equation}
  \bar{X}_j^{\mathrm{src}} = X^{\otimes 7} = \bar{X}_{\ell_j}^{\mathrm{host}},
  \qquad
  \bar{Z}_j^{\mathrm{src}} = Z^{\otimes 7} = \bar{Z}_{\ell_j}^{\mathrm{host}}.
  \label{eq:inplace-logicals}
\end{equation}
Because all host checks commute with these shared logical operators, measuring
one round of host checks projects all $k$ source blocks directly into the host
codespace while preserving all $k$ logical $T$ states in place. Furthermore,
ordering the seven qubits of each Steane block so that its stabilizer group is
invariant under the BB row shifts makes $50\%$ of the source and host stabilizer
groups overlap (\Cref{app:constructions}), following the same stabilizer-overlap
principle used in single-state escape~\cite{gidney_magic_2024}. These
overlapping stabilizers, realized as products of host checks equal to products
of Steane checks, form deterministic parities in the physical measurement record
and reveal residual source errors and switching faults before batch acceptance.

We construct and verify full-block in-place switching circuits for four
distance-6 self-dual BB codes with $k = 6, 8, 10, 14$: $[[42,6,6]]$,
$[[56,8,6]]$, $[[70,10,6]]$, and $[[98,14,6]]$. For example, eight Steane
source blocks fill the 56 data qubits of one $[[56,8,6]]$ host block
[\Cref{fig:pesc-protocol}(c)]. To reach distance $d = 8$, we use a two-step
in-place switch. First, six Steane states switch into the $[[42,6,6]]$
self-dual BB code. Second, two auxiliary Bell pairs per row expand this block
into the $[[66,6,8]]$ self-dual BB code~\cite{xu_batched_2025}
(\Cref{app:constructions}).

\emph{Method 2: Logical teleportation via homomorphic CNOTs.---}In-place
switching requires the host code to hold disjoint seven-qubit $X$ and $Z$
logicals on the same physical supports. Many high-rate qLDPC codes do not meet
this requirement. For example, in both the $[[72,12,6]]$ Half-Gross
code~\cite{symons2026sequences} and the $[[144,12,12]]$ Gross
code~\cite{bravyi2024memory}, every operator support that commutes with both
$H_X$ and $H_Z$ has even weight (\Cref{app:constructions}). Because
anticommuting $X$ and $Z$ operators on the same support require odd weight,
neither code admits bare seven-qubit Steane logicals on identical supports.

Logical teleportation via homomorphic CNOTs (hCNOTs) removes this restriction by
keeping source and host data qubits disjoint [\Cref{fig:pesc-protocol}(d)]. A
chain map between the source and host CSS codes defines a physical CNOT
circuit~\cite{benhemou2026chain}. This circuit applies logical CNOTs in parallel
from source $j$ to host logical qubit $\ell_j$ while mapping source stabilizers
into host stabilizers. To execute teleportation, the host block initializes its
target logical qubits in $\ket{0}^{\otimes m}$ with one round of host checks.
The hCNOT circuit then couples each cultivated $\ket{T}$ source block to its
target host logical qubit. Destructive $X$-basis readout of source block $j$
yields logical bit $s_j \in \{0, 1\}$, which applies a
$(\bar{Z}_{\ell_j}^{\mathrm{host}})^{s_j}$ Pauli-frame update on the host
[\Cref{fig:pesc-protocol}(d)]. A final round of host checks detects transfer
faults before batch acceptance. On the $[[72,12,6]]$ Half-Gross host, we
construct a four-state hCNOT circuit (\Cref{app:constructions}). It
transfers four Steane states into native logical
qubits $0$--$3$~\cite{symons2026sequences} using 144 physical CNOTs in nine
cross-block layers.

\emph{Operating points and scaling limits.---}We evaluate both parallel escape
methods under uniform circuit-level depolarizing noise at $p = 10^{-3}$
[\Cref{fig:pesc-tradeoff}]. Each simulation couples exact non-Clifford
distance-3 Steane cultivation sources~\cite{gidney_magic_2024,chase_clifft_2026}
(retaining residual source syndromes) to noisy host transfer
circuits~\cite{gidney2021stim} (\Cref{app:boundary}). For in-place switching
[\Cref{fig:pesc-tradeoff}(a,b)], hard postselection achieves mean marginal
infidelities from $8.80 \times 10^{-7}$ to $1.26 \times 10^{-6}$ across all
five fully occupied BB hosts. As a representative case, consider the
eight-state $[[56,8,6]]$ host under hard postselection. It achieves
$\bar{\epsilon}_T = 8.97 \times 10^{-7}$ at conditional acceptance
$P(A \mid C) = 38.7\%$ (escape discard rate $61.3\%$) and end-to-end acceptance
$P(A) = 3.12\%$. Its spacetime cost is $V_T = 1.36 \times 10^{4}$ active
qubit-ticks per delivered $T$ state. Under hard postselection, the two-step
$[[66,6,8]]$ host reaches $\bar{\epsilon}_T = 1.24 \times 10^{-6}$ at
$P(A) = 3.34\%$, and its spacetime cost is $V_T = 1.46 \times 10^{4}$ active
qubit-ticks per delivered $T$ state, delivering distance-8 magic states at
comparable per-state overhead. Relaxing from hard to soft postselection reduces
both discard rate and spacetime cost smoothly along each host curve
(\Cref{app:operating_points}).

For four Steane source blocks teleported into the $[[72,12,6]]$ Half-Gross host
[\Cref{fig:pesc-tradeoff}(c,d)], open-boundary soft postselection accepts
low-risk nonzero physical check parities
(\Cref{app:constructions,app:boundary}).
At the highest-yield soft operating point, conditional acceptance is
$P(A \mid C) = 7.58\%$ (escape discard rate $92.4\%$) and end-to-end acceptance
is $P(A) = 2.15\%$. This point reaches
$\bar{\epsilon}_T = 2.93 \times 10^{-6}$ at spacetime cost
$V_T = 4.03 \times 10^{4}$ active qubit-ticks per delivered $T$ state.
Tightening the risk threshold lowers infidelity smoothly along the soft curve to
the hard-postselection endpoint at $\bar{\epsilon}_T = 2.00 \times 10^{-6}$. At
this hard operating point, conditional acceptance is $P(A \mid C) = 5.41\%$,
end-to-end acceptance is $P(A) = 1.53\%$, and spacetime cost is
$V_T = 5.65 \times 10^{4}$ active qubit-ticks per delivered $T$ state.
Enforcing the open-boundary criterion matters quantitatively on this circuit.
At matched conditional acceptance $P(A \mid C) = 6.00\%$, allowing ideal
terminal checks into postselection underestimates $\bar{\epsilon}_T$ by
$7.12 \times 10^{-7}$ ($2.26 \times 10^{-6}$ open versus $1.54 \times 10^{-6}$
closed; \Cref{app:boundary}).

We also scale hCNOT teleportation to full-block occupancy on the
$[[144,12,12]]$ Gross host. An 11-layer, 594-CNOT circuit transfers $m = 12$
cultivated $T$ states into all 12 native logical qubits under soft
postselection. At $p = 10^{-3}$, it achieves $\bar{\epsilon}_T = 1.20
\times 10^{-6}$,
while whole-batch conditional acceptance drops to $P(A \mid C) = 0.192\%$
(end-to-end $P(A) = 4.38 \times 10^{-5}$). Lowering physical noise restores
whole-batch throughput and reduces infidelity rapidly (\Cref{app:gross_sweep}).
The same circuit reaches $P(A \mid C) = 29.9\%$ ($P(A) = 14.0\%$) and
$\bar{\epsilon}_T = 1.94 \times 10^{-8}$ at $p = 2 \times 10^{-4}$, and
$P(A \mid C) = 54.9\%$ ($P(A) = 37.6\%$) with
$\bar{\epsilon}_T = 3.95 \times 10^{-9}$ at $p = 10^{-4}$. By contrast,
in-place switching incurs substantially higher overhead on a host lacking
native row supports. On the Gross code at $p = 10^{-3}$, an eight-state
in-place circuit with local source verification yields
$\bar{\epsilon}_T = 5.53 \times 10^{-6}$ with conditional acceptance
$P(A \mid C) = 0.0408\%$ ($P(A) = 3.28 \times 10^{-5}$), trailing the 12-state
hCNOT circuit in occupancy, fidelity, and yield. Conversely, eight-state hCNOT
teleportation into the $[[56,8,6]]$ self-dual BB host trails in-place switching
in fidelity, yield, and spacetime cost (\Cref{app:operating_points}).

\emph{Discussion.---}Our results show that cultivated magic states can enter
high-rate qLDPC blocks in parallel at high fidelity and low spacetime cost.
In-place code switching achieves the lowest infidelity and spacetime cost on
self-dual BB hosts with disjoint source logicals. Homomorphic CNOT
teleportation extends parallel escape to general CSS qLDPC codes such as the
Half-Gross and Gross codes. Systematic end-to-end comparisons across
magic-state factories~\cite{litinski_magic_2019,xu_distilling_2026} under
shared routing and hardware assumptions remain an important direction for
future work.

\emph{Note added.---}While completing this manuscript, we became aware of
concurrent independent work by Yu \textit{et al.}~\cite{yu_efficient_2026},
which also loads cultivated Steane states into high-rate self-dual qLDPC
(bicycle-chain) codes via direct, measurement-based code switching,
incorporating a global double check, a two-switch path to higher distance, and
addressable logical $T$- and $S$-state preparation. Our work studies both
in-place code switching on self-dual BB hosts and logical teleportation via
homomorphic CNOTs for general CSS qLDPC codes such as the Half-Gross and Gross
codes, evaluated within a unified open-boundary postselection framework using
exact non-Clifford cultivation sources.

\emph{Acknowledgments.---}The authors thank Qian Xu for helpful discussions.
This material is based upon work supported
by NSF QLCI Practiqal (under award OSI-2552449). YD acknowledges
partial support by the National Science Foundation (under awards
CCF-2312754 and CCF-2338063), by the U.S. Department of Energy,
Office of Science, National Quantum Information Science Research
Center, Co-design Center for Quantum Advantage (C2QA) under Contract
No. DE-SC0012704, by Quantum CT (under NSF Engines award
ITE-2302908), by Air Force Office of Scientific Research MURI
(FA9550-26-1-B036), by Boehringer Ingelheim, and by NSF NQVL-ERASE
(under award OSI-2435244). External interest disclosure: YD is a
consultant and equity holder of Toric Labs and D-Wave Quantum.

\emph{Data and Code Availability.---}All circuits, simulation and verification
scripts, and numerical datasets supporting this study are available at
\href{https://github.com/kunliu7/parallel-escaping}{\nolinkurl{github.com/kunliu7/parallel-escaping}}.

\emph{AI Use Disclosure.---}The authors conceived all research ideas, protocol
designs, and scientific conclusions. During this project, the authors used
OpenAI GPT 6.2 Astra and Google Gemini 4 Neon to assist with circuit search and
optimization, simulation and plotting scripts, data analysis workflows, and
editing manuscript text. The authors directed all work,
independently verified all derivations, numerical results, and figures
against the primary code and data, and take full responsibility for the content
of this manuscript.

\appendix
\crefalias{section}{appendix}
\setcounter{secnumdepth}{1}

\section{Logical transfers and circuit verification}
\label{app:constructions}

This appendix derives the ideal logical maps for both parallel escape
methods and
records the verified code constructions. We first prove row compatibility for
self-dual BB hosts and specify the two-step switch to distance $d = 8$. We then
prove the joint-kernel obstruction on the Half-Gross and Gross codes, derive the
hCNOT chain-map and Pauli-frame equations, and summarize our circuit-level
verification.

\emph{Self-dual BB family and in-place compatibility.---}Following
Ref.~\cite{xu_batched_2025}, each distance-6
self-dual BB host uses $n = 14L$ physical data qubits arranged as two
$L \times 7$ sheets, giving $2L$ disjoint seven-qubit rows. Let $P_r$ denote the
$r \times r$ cyclic shift matrix with $(P_r)_{i,\, i+1 \bmod r} = 1$. We define
the $7L \times 7L$ left-sheet block and check matrices as
\begin{align}
  B &= I_L \otimes (I_7 + P_7^a) + P_L \otimes (P_7^b + P_7^c), \nonumber \\
  H_X &= H_Z = [B \mid B^T],
  \label{eq:bb-check}
\end{align}
over $\mathbb{F}_2$. Here the left and right $7L$-column blocks $B$ and $B^T$
act on the two $L \times 7$ sheets of data qubits, respectively. Ordering each
sheet row by row, the first tensor factor ($I_L$ or $P_L$) indexes the $L$
seven-qubit rows of a sheet, while the second acts within each seven-qubit row
as a $7 \times 7$ block. Because $B$ and $B^T$ are polynomials in the commuting
shift matrices $P_L \otimes I_7$ and $I_L \otimes P_7$, they satisfy
$B B^T = B^T B$ and thus $H_X H_Z^T = 0 \pmod 2$.

Viewed as $L \times L$ block matrices of $7 \times 7$ blocks, each check in $B$
(and likewise in $B^T$) touches two distinct seven-qubit rows of its sheet (for
$L \ge 2$) via the blocks $I_7 + P_7^{\pm a}$ and $P_7^{\pm b} + P_7^{\pm c}$.
With $a \not\equiv 0$ and $b \not\equiv c \pmod 7$, each of these $7 \times 7$
blocks has row weight 2, so every host check in $H_X = H_Z = [B \mid B^T]$
overlaps every seven-qubit row on either 0 or 2 data qubits. As a result, the
weight-7 operators $X^{\otimes 7}$ and $Z^{\otimes 7}$ on row $j$ commute with
every check in $H_X$ and $H_Z$. They anticommute with each other because 7 is
odd, and they commute across disjoint rows. Placing one $[[7,1,3]]$ Steane
source block on each row therefore satisfies \Cref{eq:inplace-logicals} for all
$k = 2L$ logical qubits. Measuring one round of host checks projects all $k$
blocks into the host codespace in place. Each seven-qubit row admits 30
inequivalent placements of a Steane code, all sharing the same logical operators
$X^{\otimes 7}$ and $Z^{\otimes 7}$. Ordering the seven qubits of each row as a
cyclic Steane code (so its stabilizer group is invariant under $P_7$) maximizes
overlap with the host checks: the source and host stabilizer groups share $3L$
independent generators per CSS axis ($50\%$ of all $6L$ generators). Products of
host checks whose physical support reduces to products of Steane checks
therefore form deterministic parities in the first check round, revealing both
residual source syndromes and switching faults before batch acceptance.
\Cref{tab:bb-params} lists the verified self-dual BB parameters.

\begin{table}[t]
  \centering
  \caption{Parameters of the verified self-dual BB host codes for full-block
    in-place code switching. The four distance-6 codes use \Cref{eq:bb-check}.
    The distance-8 $[[66,6,8]]$ code uses $B_w$ with $(a,b,c) = (3,2,4)$ for
    both the intermediate $[[42,6,6]]$ ($w = 7$) and target $[[66,6,8]]$
  ($w = 11$) steps~\cite{xu_batched_2025}.}
  \label{tab:bb-params}
  \begin{tabular}{@{}lcccc@{}}
    \toprule
    Host code $[[n,k,d]]$ & $L$ & Sheet width $w$ & $(a,b,c)$ & Steps \\
    \midrule
    $[[42,6,6]]$ & 3 & 7 & $(3,1,2)$ & 1 \\
    $[[56,8,6]]$ & 4 & 7 & $(3,0,2)$ & 1 \\
    $[[70,10,6]]$ & 5 & 7 & $(3,0,2)$ & 1 \\
    $[[98,14,6]]$ & 7 & 7 & $(3,1,2)$ & 1 \\
    $[[66,6,8]]$ & 3 & $7 \to 11$ & $(3,2,4)$ & 2 \\
    \bottomrule
  \end{tabular}
\end{table}

\emph{Two-step in-place switch to $[[66,6,8]]$.---}To reach distance $d = 8$, we
use the self-dual BB codes of Ref.~\cite{xu_batched_2025}. They have
$B_w = I_3 \otimes (I_w + P_w^3) + P_3 \otimes (P_w^2 + P_w^4)$ and
$H_X = H_Z = [B_w \mid B_w^T]$ for $w = 7$ ($[[42,6,6]]$) and $w = 11$
($[[66,6,8]]$). Switching six Steane blocks directly into $[[66,6,8]]$
produces too few first-round deterministic parities to distinguish single-source
errors. Instead, six Steane blocks first switch in place into the intermediate
$[[42,6,6]]$ code ($w = 7$, $(a,b,c) = (3,2,4)$). Next, the seven
qubits of each row occupy columns
$(0,1,2,6,8,5,3)$ of an 11-qubit row in $[[66,6,8]]$. The four new columns
$\{4,7,9,10\}$ in each row are initialized as two auxiliary Bell pairs, $(4,7)$
and $(9,10)$, before measuring the $[[66,6,8]]$ checks. This two-step circuit
preserves all six row logicals in place and achieves circuit fault distance
$d_{\mathrm{esc}} = 3$ under ideal cultivation and hard postselection.

\emph{Joint-kernel obstruction on Half-Gross and Gross.---}Suppose a bare
seven-qubit subset $R$ ($|R| = 7$) supports both a host $X$ logical $X(R)$ and a
host $Z$ logical $Z(R)$ on a CSS host code. Its binary indicator vector
$r \in \mathbb{F}_2^n$ must satisfy $H_X r^T = 0$ and $H_Z r^T = 0$, so
$r \in \ker H_X \cap \ker H_Z$. Moreover, $|r|$ must be odd so that $X(R)$ and
$Z(R)$ anticommute. Over $\mathbb{F}_2$, the joint kernel
$\ker H_X \cap \ker H_Z$ has dimension 24 for the $[[72,12,6]]$ Half-Gross code
and dimension 32 for the $[[144,12,12]]$ Gross code. In both codes,
every basis vector of this joint kernel has even Hamming weight.
Hence neither code admits bare seven-qubit
in-place logicals on identical supports in any logical basis.

\emph{Homomorphic CNOT chain maps and Pauli frame.---}Keep $m$ Steane source
blocks ($n_{\mathrm{src}} = 7m$) disjoint from the host block
($n_{\mathrm{host}} = n$). Let
$M \in \mathbb{F}_2^{n_{\mathrm{host}} \times n_{\mathrm{src}}}$ be the
biadjacency matrix of cross-block physical CNOTs with controls in the sources
and targets in the host. Under this CNOT layer,
$X(x_s) \otimes I \mapsto X(x_s) \otimes X(x_s M^T)$ and
$I \otimes Z(z_h) \mapsto Z(z_h M) \otimes Z(z_h)$. Preserving the joint CSS
stabilizer group requires binary matrices $M_X$ and $M_Z$ satisfying the
chain-map conditions~\cite{benhemou2026chain}
\begin{equation}
  H_X^{\mathrm{src}} M^T = M_X H_X^{\mathrm{host}}, \qquad
  H_Z^{\mathrm{host}} M = M_Z H_Z^{\mathrm{src}}.
  \label{eq:chain-map}
\end{equation}
Here each row of $M_X$ specifies which host $X$ checks combine to match a
propagated source $X$ check, and each row of $M_Z$ specifies which source $Z$
checks combine to match a back-propagated host $Z$ check. When source
logical supports $(x_j^{\mathrm{src}}, z_j^{\mathrm{src}})$ and
host logical supports $(x_{\ell_j}^{\mathrm{host}}, z_{\ell_j}^{\mathrm{host}})$
satisfy $x_j^{\mathrm{src}} M^T \equiv x_{\ell_j}^{\mathrm{host}}$ modulo
$\mathrm{row}(H_X^{\mathrm{host}})$ and
$z_{\ell_j}^{\mathrm{host}} M \equiv z_j^{\mathrm{src}}$ modulo
$\mathrm{row}(H_Z^{\mathrm{src}})$, the physical CNOTs apply logical CNOTs from
source $j$ to host logical qubit $\ell_j$ in parallel.

To track the teleportation Pauli frame, initialize host logical qubit $\ell_j$
in $\ket{0}$ with stabilizer $\bar{Z}_{\ell_j}^{\mathrm{host}} = +1$. Applying
the logical CNOT maps
\begin{align}
  \bar{X}_j^{\mathrm{src}} &\mapsto
  \bar{X}_j^{\mathrm{src}}\bar{X}_{\ell_j}^{\mathrm{host}}, \qquad
  \bar{Z}_j^{\mathrm{src}} \mapsto \bar{Z}_j^{\mathrm{src}}, \nonumber \\
  \bar{Z}_{\ell_j}^{\mathrm{host}} &\mapsto
  \bar{Z}_j^{\mathrm{src}}\bar{Z}_{\ell_j}^{\mathrm{host}} = +1.
  \label{eq:cnot-flow}
\end{align}
Multiplying $\bar{Z}_j^{\mathrm{src}}$ by the $+1$ stabilizer
$\bar{Z}_j^{\mathrm{src}}\bar{Z}_{\ell_j}^{\mathrm{host}}$ gives
$\bar{Z}_j^{\mathrm{src}} \mapsto \bar{Z}_{\ell_j}^{\mathrm{host}}$. Measuring
source block $j$ destructively in the $X$ basis yields logical eigenvalue
$\bar{X}_j^{\mathrm{src}} = (-1)^{s_j}$ ($s_j \in \{0,1\}$), leaving
$\bar{X}_j^{\mathrm{src}} \mapsto (-1)^{s_j}\bar{X}_{\ell_j}^{\mathrm{host}}$.
Applying the classical Pauli-frame update
$(\bar{Z}_{\ell_j}^{\mathrm{host}})^{s_j}$ cancels this sign and realizes
\Cref{eq:logical-map}. Additional signs from physical host checks enter $u_j$
and $v_j$ linearly. Only the $m$ target logical qubits $\ell_1, \dots, \ell_m$
need to be initialized in $\ket{0}$. For any spectator logical qubit
$\ell' \notin \{\ell_1, \dots, \ell_m\}$, symplectic orthogonality implies
$z_{\ell'}^{\mathrm{host}} M \in \mathrm{row}(H_Z^{\mathrm{src}})$, so the
ideal hCNOT teleportation acts as the identity on all remaining $k - m$ host
logical qubits and is logically addressable to the chosen target subset.

\begin{figure}[t]
  \centering
  \includegraphics[width=\columnwidth]{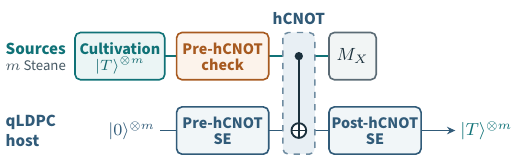}
  \caption{\textbf{Stage layout of the hCNOT teleportation circuit.}
    Both the four-state Half-Gross circuit and the twelve-state Gross circuit
    follow this sequence. Cultivation prepares $\ket{T}^{\otimes m}$ on $m$
    Steane source blocks, while initializing host data qubits and running one
    round of pre-hCNOT host syndrome extraction (SE) prepares
    $\ket{0}^{\otimes m}$ on the host. Each source block then
    undergoes a pre-hCNOT check (verified Steane-style $Z$ and $X$ ancilla
    checks) before the layered cross-block hCNOT. Destructive $X$-basis readout
    ($M_X$) of each source qubit runs immediately after its final CNOT, and one
  round of post-hCNOT host SE completes the transfer.}
  \label{fig:hcnot-circuit}
\end{figure}

\emph{hCNOT circuit and Half-Gross verification.---}Both our
four-state Half-Gross circuit and our twelve-state Gross circuit share the
circuit layout in \Cref{fig:hcnot-circuit}. First, cultivation prepares
$\ket{T}^{\otimes m}$ on $m$ Steane source blocks, and one round of pre-hCNOT
host syndrome extraction (SE) prepares $\ket{0}^{\otimes m}$ on the target
logical qubits. Before the cross-block hCNOT, each source block undergoes a
pre-hCNOT check consisting of verified Steane-style $Z$ and $X$ ancilla checks.
Omitting this check still preserves circuit fault distance
$d_{\mathrm{esc}} = 3$
under ideal cultivation. Including it, however, substantially lowers logical
infidelity under noisy cultivation by detecting residual source errors before
coupling. We then measure
each source data qubit destructively in the
$X$ basis ($M_X$) immediately after its final CNOT to suppress idling errors.
Finally, one round of post-hCNOT host SE detects transfer faults before batch
acceptance.

On the $[[72,12,6]]$ Half-Gross host, this four-state circuit targets native
logical qubits $0$--$3$~\cite{symons2026sequences} using 144 cross-block
physical CNOTs in nine layers.
For every BB,
Half-Gross, and Gross circuit in this paper, signed stabilizer simulations
verify all $2m$ logical operator flows and source-syndrome propagation. On the
Half-Gross circuit, postselection requires all source-check and host
$X$-check parities to vanish. For the post-hCNOT host $Z$ syndrome, hard
postselection accepts only the zero syndrome, while soft postselection also
allows vetted single-qubit $X$-error syndromes. We exhaustively enumerate all
weight-$\le 2$ faults and discard any candidate pattern for which two such
faults share the same terminal syndrome while inducing different logical
errors. The remaining vetted patterns each admit unique recovery for all
weight-$\le 2$ faults, certifying $d_{\mathrm{esc}} \ge 3$. Conversely, flipping
the three
$M_X$ readout outcomes on any weight-3 representative of
$\bar{X}_j^{\mathrm{src}}$
leaves every check parity zero, because these readout flips occur after all
cross-block CNOTs and overlap every Steane $X$ check evenly. At the same time,
they flip the inferred frame bit $s_j$ and induce a logical
$\bar{Z}_{\ell_j}^{\mathrm{host}}$
error, certifying $d_{\mathrm{esc}} = 3$.

\section{Open-boundary postselection and error estimation}
\label{app:boundary}

This appendix specifies the open-boundary information split, the circuit-level
noise model, our coupled simulation, and soft postselection. It also
presents the paired open- versus closed-boundary comparison on the four-state
Half-Gross circuit.

\emph{Information boundary.---}\Cref{tab:boundary-info} separates the three
classes of measurement data in our evaluation. Open-boundary postselection reads
only the physical measurement record available at delivery time, following
Ref.~\cite{mehta_practical_2026}. Ideal terminal checks of the host block never
enter the batch acceptance decision. They serve only to compute a diagnostic
Pauli-frame recovery after acceptance so output quality can be scored.

\begin{table}[t]
  \centering
  \footnotesize
  \setlength{\tabcolsep}{3pt}
  \caption{Information boundary separating live batch acceptance from diagnostic
  fidelity scoring.}
  \label{tab:boundary-info}
  \begin{tabular}{@{}lcc@{}}
    \toprule
    Record class & At acceptance & After acceptance \\
    \midrule
    Physical measurement record & Yes & Pauli frame \\
    Ideal terminal syndrome & No & Diagnostic recovery \\
    Ideal logical observables & No & Scoring $\bar{\epsilon}_T$ \\
    \bottomrule
  \end{tabular}
\end{table}

\emph{Noise model and coupled Clifft--Stim simulation.---}All circuit
simulations use uniform circuit-level depolarizing noise at physical error rate
$p$. Each two-qubit CNOT gate is followed by two-qubit depolarizing noise of
strength $p$. Each single-qubit gate and each idle qubit per tick undergoes
single-qubit depolarizing noise of strength $p$. $Z$-basis ($X$-basis) resets
suffer $X$ ($Z$) errors with probability $p$, and $Z$-basis ($X$-basis)
measurements flip outcomes with probability $p$.

\begin{table*}[t]
  \centering
  \footnotesize
  \setlength{\tabcolsep}{2.2pt}
  \caption{Representative operating points at $p = 10^{-3}$ uniform
    circuit-level depolarizing noise matching \Cref{fig:pesc-tradeoff}. Columns
    list host code, batch occupancy $m/k$, postselection policy (showing the
      third soft-postselection threshold on $[[56,8,6]]$ and the soft
    endpoint on $[[72,12,6]]$), source heralding probability $P(C)$,
    conditional acceptance $P(A \mid C)$, end-to-end acceptance $P(A)$, mean
    marginal infidelity $\bar{\epsilon}_T$ with pointwise approximate $95\%$
    intervals, noiseless-transfer baseline $\epsilon_0$, worst
    single-qubit marginal infidelity, whole-batch joint infidelity, and
    spacetime cost $V_T$ in active qubit-ticks per delivered $T$ state. Dashes
  indicate operating points without a noiseless-transfer baseline.}
  \label{tab:operating-points}
  \begin{tabular}{@{}llcccccccc@{}}
    \toprule
    Host ($m/k$) & Policy & $P(C)$ & $P(A \mid C)$ & $P(A)$ &
    $\bar{\epsilon}_T$ ($95\%$ CI) & $\epsilon_0$ & Worst &
    Joint & $V_T$ \\
    \midrule
    $[[42,6,6]]$ ($6/6$) & In-place hard & $15.1\%$ & $49.1\%$ & $7.42\%$ &
    $1.26\,[1.23,1.28]\times 10^{-6}$ & $5.43\times 10^{-7}$ &
    $1.29\times 10^{-6}$ & $5.98\times 10^{-6}$ & $6.10\times 10^{3}$ \\
    $[[56,8,6]]$ ($8/8$) & In-place hard & $8.04\%$ & $38.7\%$ & $3.12\%$ &
    $8.97\,[8.86,9.08]\times 10^{-7}$ & $5.37\times 10^{-7}$ &
    $9.23\times 10^{-7}$ & $6.60\times 10^{-6}$ & $1.36\times 10^{4}$ \\
    $[[56,8,6]]$ ($8/8$) & In-place soft & $8.04\%$ & $43.6\%$ &
    $3.50\%$ & $1.89\,[1.85,1.94]\times 10^{-6}$ & $5.37\times 10^{-7}$ &
    $1.93\times 10^{-6}$ & $1.08\times 10^{-5}$ & $1.21\times 10^{4}$ \\
    $[[70,10,6]]$ ($10/10$) & In-place hard & $4.28\%$ & $30.6\%$ & $1.31\%$ &
    $8.80\,[8.70,8.90]\times 10^{-7}$ & $5.36\times 10^{-7}$ &
    $9.15\times 10^{-7}$ & $8.22\times 10^{-6}$ & $3.10\times 10^{4}$ \\
    $[[98,14,6]]$ ($14/14$) & In-place hard & $1.22\%$ & $19.0\%$ & $0.231\%$ &
    $8.87\,[8.72,9.01]\times 10^{-7}$ & $5.35\times 10^{-7}$ &
    $9.21\times 10^{-7}$ & $1.15\times 10^{-5}$ & $1.68\times 10^{5}$ \\
    $[[66,6,8]]$ ($6/6$) & Two-step hard & $15.1\%$ & $22.1\%$ & $3.34\%$ &
    $1.24\,[1.18,1.30]\times 10^{-6}$ & $6.93\times 10^{-7}$ &
    $1.50\times 10^{-6}$ & $6.17\times 10^{-6}$ & $1.46\times 10^{4}$ \\
    $[[72,12,6]]$ ($4/12$) & hCNOT soft & $28.4\%$ & $7.58\%$ &
    $2.15\%$ & $2.93\,[2.75,3.11]\times 10^{-6}$ & --- &
    $3.09\times 10^{-6}$ & $9.26\times 10^{-6}$ & $4.03\times 10^{4}$ \\
    $[[72,12,6]]$ ($4/12$) & hCNOT hard & $28.4\%$ & $5.41\%$ & $1.53\%$ &
    $2.00\,[1.89,2.11]\times 10^{-6}$ & --- &
    $2.13\times 10^{-6}$ & $6.89\times 10^{-6}$ & $5.65\times 10^{4}$ \\
    \bottomrule
  \end{tabular}
\end{table*}

Direct end-to-end non-Clifford simulation of $m$ cultivation sources coupled to
a large qLDPC host is intractable at the sample counts needed to resolve
$10^{-6}$ logical infidelities. Because non-Clifford $T$ gates appear only
inside the independent distance-3 Steane cultivation
sources~\cite{gidney_magic_2024}, we factor the simulation exactly at the
source--host interface. Each $[[7,1,3]]$ Steane source block has $n - k = 6$
independent stabilizer generators (three $X$ and three $Z$), so faults
undetected by its physical cultivation checks leave a heralded source in one of
$2^6 = 64$ Steane syndrome sectors $s \in \mathbb{F}_2^6$ (defined by the
noiseless eigenvalues of the six Steane stabilizers). We
simulate one source exactly with
Clifft~\cite{chase_clifft_2026}; at $p = 10^{-3}$, it passes its 14 physical
cultivation checks with probability $72.97\%$. Writing
$\ket{T}\bra{T} = (I + T_+)/2$ with equatorial $T$ axes
$T_\pm = (X \pm Y)/\sqrt{2}$, any subsequent logical Pauli error
$P \in \{I, X, Y, Z\}$ gives
\begin{equation}
  \braket{T | P \rho_s P | T} =
  \begin{cases}
    \frac{1}{2}\bigl[1 \pm \mathrm{Tr}(\rho_s T_+)\bigr], & P =
    I\ (+),\; Z\ (-), \\
    \frac{1}{2}\bigl[1 \pm \mathrm{Tr}(\rho_s T_-)\bigr], & P =
    X\ (+),\; Y\ (-),
  \end{cases}
  \label{eq:t-axis-coupling}
\end{equation}
where $\rho_s$ is the conditional logical state in sector $s$. Retaining all 64
sector probabilities and both expectations $\mathrm{Tr}(\rho_s T_\pm)$ couples
the non-Clifford Clifft source distribution without approximation to the exact
Pauli error channels of the purely Clifford host transfer circuits simulated in
Stim~\cite{gidney2021stim}. This coupled channel captures cross-stage mixed
faults in which a residual source error and a host fault cancel on the physical
measurement record. To validate this interface factorization, we also run
smaller-sample full-circuit Clifft simulations containing all physical $T$
gates; the resulting batch-acceptance rates agree with our coupled Clifft--Stim
estimates within binomial confidence intervals.

\emph{Soft postselection.---}Soft postselection
separates offline risk calibration from real-time batch acceptance. Offline, we
rank a vetted set of candidate physical parity patterns (such as the vetted
post-hCNOT host $Z$ syndromes on Half-Gross, \Cref{app:constructions}) by their
estimated conditional logical infidelity and freeze this lookup table on a
calibration set of independent simulation groups. At delivery time, a heralded
batch is accepted only if its physical measurement record passes any required
hard parity checks and matches a table entry with risk at or below the chosen
threshold; any unlisted or above-threshold record is discarded. We then
evaluate yield and infidelity on a disjoint held-out set (8 calibration groups
and 16 evaluation groups on Half-Gross) to avoid selection bias.

\begin{figure}[t]
  \centering
  \includegraphics[width=\columnwidth]{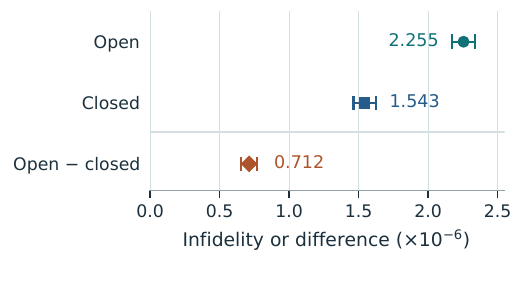}
  \caption{\textbf{Effect of the postselection boundary at matched yield.}
    Open and closed postselection rules on the same four-state Half-Gross hCNOT
    circuit at $p = 10^{-3}$ each achieve conditional acceptance
    $P(A \mid C) = 6.00\%$ on 16 held-out evaluation groups. The closed rule
    additionally checks ideal terminal host syndrome comparisons at batch
    acceptance. Both rules share the same post-acceptance diagnostic recovery.
    Open minus closed is $7.12 \times 10^{-7}$ with paired $95\%$ interval
  $[6.56, 7.68] \times 10^{-7}$.}
  \label{fig:pesc-boundary}
\end{figure}

\emph{Open- versus closed-boundary comparison.---}We quantify the impact of the
open-boundary criterion on the four-state Half-Gross hCNOT circuit at
$p = 10^{-3}$ [\Cref{fig:pesc-boundary}]. We compare an open rule reading only
the physical measurement record against a closed rule that also checks whether
ideal terminal host syndrome comparisons vanish. Both rules are calibrated on
eight calibration groups to the same conditional acceptance $P(A \mid
C) = 6.00\%$
($P(A) = 1.70\%$) and share the exact same diagnostic recovery after acceptance.
Evaluated on the same 16 held-out groups, the open rule gives mean marginal
infidelity $2.26 \times 10^{-6}$ ($95\%$ interval $[2.17, 2.34] \times 10^{-6}$,
joint infidelity $7.38 \times 10^{-6}$). The closed rule gives
$1.54 \times 10^{-6}$ ($[1.46, 1.62] \times 10^{-6}$, joint infidelity
$5.95 \times 10^{-6}$). The paired difference (open minus closed) is
$7.12 \times 10^{-7}$
($[6.56, 7.68] \times 10^{-7}$), confirming that including ideal terminal checks
in postselection understates the infidelity of delivered $T$
states.

\section{Operating points and spacetime cost accounting}
\label{app:operating_points}

This appendix provides the full numerical operating points plotted in
\Cref{fig:pesc-tradeoff}, including worst-qubit infidelities, whole-batch joint
infidelities, and noiseless-transfer baselines. It gives the stage-weighted form
of \Cref{eq:spacetime-cost} and records the eight-state hCNOT benchmark on the
$[[56,8,6]]$ self-dual BB host cited in the main text.

\begin{figure*}[t]
  \centering
  \includegraphics[width=\textwidth]{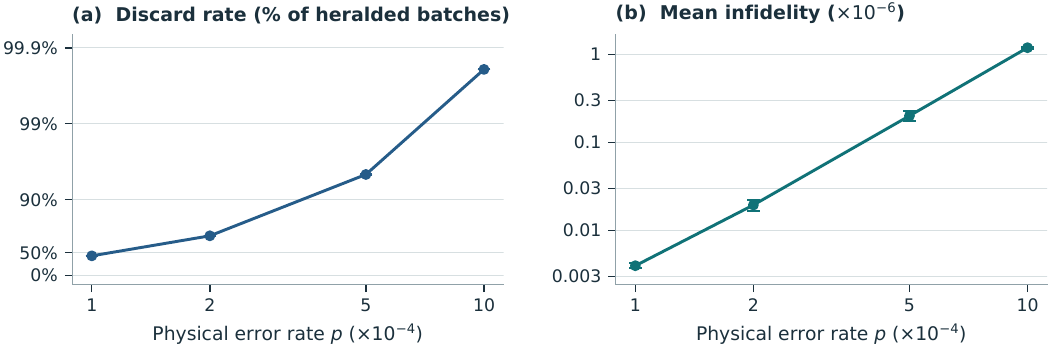}
  \caption{\textbf{Physical-noise sweep at full Gross occupancy.}
    Twelve Steane source blocks teleport into all 12 native logical
    qubits of one
    $[[144,12,12]]$ Gross host using a fixed 11-layer, 594-CNOT hCNOT circuit,
    soft postselection, and a fixed post-acceptance recovery.
    Source and host noise rates vary together. (a) Escape discard rate
    $1 - P(A \mid C)$ on heralded batches on a logarithmic surviving-fraction
    axis (end-to-end acceptance $P(A)$ per synchronous start is listed in
    \Cref{tab:gross-sweep}).
    (b) Mean marginal infidelity $\bar{\epsilon}_T$ across the 12 delivered
    logical qubits. Error bars show pointwise approximate $95\%$ simulation
  intervals.}
  \label{fig:pesc-gross12}
\end{figure*}

\emph{Per-qubit uniformity and joint fidelity.---}\Cref{tab:operating-points}
summarizes the key endpoints from \Cref{fig:pesc-tradeoff}. Across every host
and policy, the worst single logical qubit stays close to the mean marginal
infidelity $\bar{\epsilon}_T$. The whole-batch joint infidelity (the overlap
loss against $\ket{T}^{\otimes m}$) remains strictly below $m\bar{\epsilon}_T$,
reflecting bounded positive correlations across logical qubits sharing the same
host circuit. For all six self-dual BB operating points in
\Cref{tab:operating-points}, we also evaluate a noiseless-transfer
baseline $\epsilon_0$ (using the same noisy sources and postselection policy,
but noiseless host checks). Under hard postselection, in-place
switching adds only
$(3.44\text{--}7.13) \times 10^{-7}$ per delivered $T$ state above $\epsilon_0$.

\emph{Spacetime cost calculation.---}Both rows of \Cref{fig:pesc-tradeoff} use
the same synchronous active-qubit accounting. All $m$ independent 15-qubit
Steane source blocks start at tick 1 with no buffering. At the ends of source
ticks 25, 32, and 39, physical cultivation checks serve as whole-batch
early-abort checkpoints: if any source block fails a check, the entire
synchronous attempt aborts immediately. In hCNOT teleportation, host
preparation overlaps the late source ticks. The accounting assumes native
scheduled CNOT gates, immediate
classical feedback, and no extra routing overhead.

Partitioning one synchronous attempt into disjoint stages $r = 1, \dots, R$
separated by these early-abort checkpoints gives
\begin{equation}
  \mathbb{E}[V_{\mathrm{attempt}}] = \sum_{r=1}^{R} S_r W_r,
  \label{eq:spacetime-stages}
\end{equation}
where $S_r$ is the probability that all $m$ source blocks survive every
checkpoint prior to stage $r$ ($S_1 = 1$), and $W_r$ is the active physical
qubit-ticks consumed during stage $r$ across active source blocks and any
overlapping host preparation or transfer operations. Substituting
\Cref{eq:spacetime-stages} into \Cref{eq:spacetime-cost} yields
$V_T = (\sum_{r=1}^{R} S_r W_r) / [m\,P(A)]$.

\emph{Eight-state hCNOT benchmark on $[[56,8,6]]$.---}To test hCNOT
teleportation on the $[[56,8,6]]$ self-dual BB host, we construct a 7-layer,
392-CNOT cross-row chain map $M$ [\Cref{eq:chain-map}]. Both induced stabilizer
maps $H_X^{\mathrm{src}} M^T$ and $H_Z^{\mathrm{host}} M$ have full rank 24,
routing all 48 source syndromes into the host checks and source $M_X$ record.
With one round of pre-hCNOT host SE preparing $\ket{0}^{\otimes 8}$, the
circuit reaches $d_{\mathrm{esc}} = 3$ without pre-hCNOT source checks. At
$p = 10^{-3}$ under hard postselection, it gives
$\bar{\epsilon}_T = 1.17 \times 10^{-6}$, $P(A) = 1.11\%$, and
$V_T = 4.10 \times 10^{4}$ active qubit-ticks per delivered $T$ state. Relative
to in-place hard postselection (\Cref{tab:operating-points}), it incurs
$1.3\times$ the infidelity, $2.8\times$ lower acceptance, and $3.0\times$ the
spacetime cost.

\section{Physical-noise sweep on the Gross code}
\label{app:gross_sweep}

This appendix examines how physical error rate governs full-block parallel
escape into the $[[144,12,12]]$ Gross code under hCNOT teleportation. It also
records the eight-state in-place Gross benchmark cited in the main text.

\begin{table}[tb]
  \centering
  \footnotesize
  \setlength{\tabcolsep}{2.2pt}
  \caption{Full-block 12-state Gross hCNOT operating points across physical
  error rate $p$ matching \Cref{fig:pesc-gross12}.}
  \label{tab:gross-sweep}
  \begin{tabular}{@{}ccccc@{}}
    \toprule
    $p$ & $P(A \mid C)$ & $P(A)$ & $\bar{\epsilon}_T$ ($95\%$ CI) & Joint \\
    \midrule
    $10^{-4}$ & $54.9\%$ & $37.6\%$ &
    $3.95\,[3.68,4.22]\!\times\!10^{-9}$ & $4.74\!\times\!10^{-8}$ \\
    $2\!\times\!10^{-4}$ & $29.9\%$ & $14.0\%$ &
    $1.94\,[1.68,2.20]\!\times\!10^{-8}$ & $2.32\!\times\!10^{-7}$ \\
    $5\!\times\!10^{-4}$ & $4.65\%$ & $0.699\%$ &
    $2.01\,[1.76,2.25]\!\times\!10^{-7}$ & $2.31\!\times\!10^{-6}$ \\
    $10^{-3}$ & $0.192\%$ & $4.38\!\times\!10^{-5}$ &
    $1.20\,[1.16,1.23]\!\times\!10^{-6}$ & $1.39\!\times\!10^{-5}$ \\
    \bottomrule
  \end{tabular}
\end{table}

\emph{Twelve-state Gross hCNOT sweep.---}Following the circuit layout in
\Cref{fig:hcnot-circuit}, we fix a 12-state hCNOT circuit that transfers 12
cultivated Steane states into all 12 native logical qubits of one
$[[144,12,12]]$ Gross block~\cite{bravyi2024memory,yoder2025tour}. The circuit
uses 594 cross-block CNOTs in 11 layers and achieves verified circuit fault
distance $d_{\mathrm{esc}} = 3$ under ideal cultivation. We apply the same
soft-postselection rule as in \Cref{app:constructions}. All physical $X$-check
parities must vanish, while the post-hCNOT host $Z$ syndrome accepts the zero
syndrome and every single-qubit $X$-error syndrome, all of which pass
weight-$\le 2$ vetting. Performance across
$p \in \{1, 2, 5, 10\} \times 10^{-4}$ appears in \Cref{fig:pesc-gross12} and
\Cref{tab:gross-sweep}, with source and host noise scaled together.
Lowering $p$ from $10^{-3}$ to $10^{-4}$ lowers the escape discard rate from
$99.8\%$ to $45.1\%$ (raising end-to-end acceptance $P(A)$ from
$4.38 \times 10^{-5}$ to $37.6\%$) while reducing mean marginal infidelity to
$3.95 \times 10^{-9}$.

\emph{Eight-state in-place Gross benchmark.---}Because the Gross code lacks bare
seven-qubit row supports (\Cref{app:constructions}), our eight-state in-place
Gross circuit embeds eight disjoint Steane source blocks on 56 Gross data qubits
and initializes the remaining 88 data qubits as 44 $\ket{+}$ and 44 $\ket{0}$
helper qubits, mapping all eight inputs onto non-native Gross logical axes with
four spectator logical qubits fixed. Measuring Gross checks alone leaves this
helper-padded switch vulnerable to single helper-reset faults and
undetected residual
source errors (fault distance 1). To restore fault distance
$d_{\mathrm{esc}} = 3$
and suppress residual source errors, we add two protective layers: five flagged
weight-4 local Steane verification checks per source block (two $X$ and three
$Z$ checks, using two-qubit cat ancillas) after cultivation, followed by two
rounds of Gross check measurements with seven flagged source-product checks
inserted in round one. Finally, we start the Gross checks as soon as each source
data qubit finishes its last local verification gate to minimize idle errors. At
$p = 10^{-3}$ under hard postselection, eight-source heralding occurs with
probability $P(C) = 8.04\%$. Batch acceptance reaches $P(A \mid C) = 0.0408\%$
($P(A) = 3.28 \times 10^{-5}$), with mean marginal infidelity
$\bar{\epsilon}_T = 5.53 \times 10^{-6}$ ($95\%$ interval
$[5.33, 5.74] \times 10^{-6}$).

\bibliography{references}
\end{document}